\documentclass[aps]{revtex4}
\usepackage{graphicx}
\usepackage{color}
\usepackage{xcolor}
\usepackage{mathrsfs}
\usepackage{amsmath}
\usepackage{yfonts}
\newcommand{\ket}[1]{{|#1\rangle}}
\newcommand{\bra}[1]{{\langle#1|}}
\newcommand{\braket}[2]{{\langle#1|#2\rangle}}
\begin{document}

\title{Optimized Contextuality for Two-Qubits
\vspace{-2mm}}

\author{Asma Al-Qasimi}\thanks{corresponding author: alqasimi@pas.rochester.edu}
\affiliation{Department of Physics and Astronomy and Center for Coherence and Quantum Optics, University of Rochester, Rochester, NY 14627, USA}

\author{Daniel F. V. James}
\affiliation{Department of Physics, University of Toronto, Toronto, Ontario M5S 1A7, Canada}

\vspace{-2mm}
\begin{abstract} \noindent

Generalizing the ideas of Peres \cite{Peres1990}, we investigate a measure for the \emph{contextuality} of a two-qubit state and derive an analytic expression applicable to the most general mixed state. Further, we investigate the relationships contextuality has with quantum entanglement and quantum discord.
\end{abstract}

\maketitle
In quantum mechanics, when one measures a quantity, represented by an Hermitian operator $\hat{A}$, Born's rule prescribes that the outcome of the measurement will be a randomly selected eigenvalue of $\hat{A}$; let's call it $a$ \cite{Born}.  Further, the probability of obtaining $a$ is $\bra{\varphi}\hat{\Pi}_{a}\ket{\varphi}$, where $\ket{\varphi}$ is the state of the system just prior to measurement, and $\hat{\Pi}_{a}$ is the projector for the eigenvector(s) associated with $a$ (which could be of any rank). Suppose one were impatient and wanted to measure two quantities $\hat{A}$ and $\hat{B}$ \emph{simultaneously}. As before, the outcomes will be eigenvalues of $\hat{A}$ and $\hat{B}$, $a$ and $b$; but Born's rule fails to specify the probabilities $p_{a,b}$ in this case: if $\hat{A}$ were measured first then $p_{a,b} = \bra{\varphi}\hat{\Pi}_{a}\hat{\Pi}_{b}\hat{\Pi}_{a}\ket{\varphi}$, but if $\hat{B}$ were measured first it would be $p_{b,a} = \bra{\varphi}\hat{\Pi}_{b}\hat{\Pi}_{a}\hat{\Pi}_{b}\ket{\varphi}$. In this simple model of measurement, it is not specified which is correct for simultaneous measurements; since measurement is a physical process, and performing two different physical processes on a quantum system simultaneously results in a combined process which cannot be easily separated, it is hardly surprising that Born's rule fails to give a useful prediction, since it deals with one measurement at a time. However, if $\hat{A}$ and $\hat{B}$ commute, they have a common eigenbasis, and so $[\hat{\Pi}_{a},\hat{\Pi}_{b}]=0$ and then the probability is
\begin{equation}
    p_{a,b} = \bra{\varphi}\hat{\Pi}_{a}\hat{\Pi}_{b}\ket{\varphi}=p_{b,a},\label{pab}
\end{equation}
where we have used $\hat{\Pi}_{a}\hat{\Pi}_{a}=\hat{\Pi}_{a}$.  This does \emph{not} mean outcomes of simultaneous measurements of commuting observables are independent.  
In general, the probabilities of the possible values of $A$ depend on whether or not a measurement of $B$ takes place at the same time; i.e $p_{a,b}\neq p_ap_b$. In other words, the outcome of the measurement depends on the \emph{context}, and the variables in question are called \emph{contextual}.  This simple property is known as \emph{quantum contextuality}.

The study of contextuality in quantum mechanics has a storied past.  The famous Bell-Kochen-Specker theorem \cite{Bell, KS} is an important result in the attempts to formulate a hidden variable theory to explain the randomness of quantum mechanics:  For systems with three or more levels, it is impossible to devise a hidden variable theory consistent with the predictions of quantum mechanics and which will explain the outcomes of measurements of $\hat{S}_x^2$, $\hat{S}_y^2$ and $\hat{S}_z^2$ in \emph{arbitrary} systems of axes (see \cite{laloe} for an accessible modern discussion). Unlike the tests of hidden variable theories based on Bell inequalities, which depend on the state of the quantum systems involved and which have been tested experimentally, the Bell-Kochen-Specker theorem is a mathematical no-go theorem about hidden variables and is based on the formalism of quantum measurements, and is thus independent of any assumption about what state the system is in; however which variables are or are not contextual does depend on the quantum state. While the study of quantum foundational issues such as the admissibility of hidden variable theories are a compelling and profound avenue of fundamental study, the relevance to the development of quantum technologies is more indirect. Quantum computers are made of qubits \cite{ADBook}, which are two-level systems, for which the Bell-Kochen-Specker theorem is moot: indeed, Bell explicitly constructed a valid hidden variable theory of a single two-level system. Since contextuality requires commuting observables with a degenerate spectrum, it will never be a feature of single two-level systems, simply because the only projector of rank greater than 1 is the identity matrix, and measuring the identity reveals no information about the system. If contextuality plays a role in standard quantum information with qubits as the building-blocks, it must do so with \emph{multi-qubit} devices so that the number of levels in the system is greater than $3$. Thus the connection with familiar multi-qubit correlations such as entanglement or discord becomes apparent.

Contextuality has been proposed as a candidate for the role of \emph{``the''} key ingredient for quantum technologies. The debate as to what property is the underlying source of quantum advantage has led to the formations of various schools of thought, who might be defined as follows: the \emph{Entanglementarians}, who hold that quantum entanglement is ``the characteristic trait of quantum mechanics'' \cite{Schrodinger1935,JL03}; the \emph{Discorders}, who assert the primacy of quantum discord in this regard \cite{OllivierZurek,DSC08}; and the \emph{Contextualians} who assert that only contextuality holds the real answer \cite{Raussendorf13,HWVE,FShahandeh21}. With this debate in mind, our goal here is to study when and how quantum contextuality might manifest itself in quantum devices made of qubits, and how it is related to other properties such as discord and concurrence \cite{Wootters}. Previous studies have sought to quantify a degree of contexuality present in a system via empirical modeling \cite{ABM17,BCGKL22}; here, we adopt a different approach using the simple two-qubit model proposed by Peres \cite{Peres1990}. In an earlier study \cite{Asma2022}, a comparison between discord and contextuality was made, using the very basic definitions of the concept of contextuality as well as specific sets of commuting operators. We now generalize this measure of contextuality by searching through all bases that might yield a measurement that is contextual. If no such basis exists, then we conclude the state is non-contextual, with the contextuality measure giving us 0 for its value.

As a simple example of contextuality, consider a particle of spin $1$. We use a basis of the eigenvectors of $\hat{S}_z$, i.e.
\begin{equation}
\ket{1}=
\begin{bmatrix}
1\\0\\0
\end{bmatrix}, \,\,\,\,\,\,\,\,
\ket{0}=
\begin{bmatrix}
0\\1\\0
\end{bmatrix}, \,\,\,\text{and}\,\,\,\,
\ket{-1}=
\begin{bmatrix}
0\\0\\1
\end{bmatrix}.
\end{equation}
The $x$, $y$ and $z$ components of the spin (neglecting the $\hbar$ factor) will be
\begin{equation}
\hat{S}_x=\frac{1}{\sqrt{2}}
\begin{bmatrix}
0&1&0\\
1&0&1\\
0&1&0
\end{bmatrix}, 
\hspace{1cm}
\hat{S}_y=\frac{1}{\sqrt{2}}
\begin{bmatrix}
0&-i&0\\
i&0&-i\\
0&i&0
\end{bmatrix}, 
\hspace{1cm}
\hat{S}_z=
\begin{bmatrix}
1&0&0\\
0&0&0\\
0&0&-1
\end{bmatrix}.
\end{equation}
Suppose the particle is prepared in the spin state $\ket{\varphi}=\ket{1}$. If we measure the z-component of the spin, $\hat{S}_z$, the outcome will be $1$ with probability $1$, and, after the measurement, the system will still be in state $\ket{1}$. 
Now suppose we then measure $\hat{S}_x$; the eigenvalues of $\hat{S}_x$ are -1,0 and 1, with associated eigenvectors 
$\ket{\xi_{1}}=(\ket{-1}+\sqrt{2}\ket{0}+\ket{1})/2$, 
$\ket{\xi_{0}}=(\ket{-1}-\ket{1})/\sqrt{2}$, and 
$\ket{\xi_{-1}}=(\ket{-1}-\sqrt{2}\ket{0}+\ket{1})/2$.  The possible outcomes of this second measurement will be $-1$, $0$ and $1$, with probabilities 
$p^{(ZX)}_{1,-1}=|\braket{\xi_{-1}}{1}|^2=1/4$,  
$p^{(ZX)}_{1,0}=|\braket{\xi_{0}}{1}|^2=1/2$,
and 
$p^{(ZX)}_{1,1}=|\braket{\xi_{1}}{1}|^2=1/4$.
If instead we measured $\hat{S}_x$ first, we find it takes the values $-1$, $0$ and $1$  with probability $1/4$, $1/2$ and $1/4$ respectively. If we then measure $\hat{S}_z$, it can take values $-1$, $0$ and $1$ both with a variety of probabilities; thus $p^{(XZ)}_{-1,-1}=p^{(XZ)}_{-1,1}=p^{(XZ)}_{1,-1}=p^{(XZ)}_{1,1}=1/16$, 
$p^{(XZ)}_{0,1}=p^{(XZ)}_{0,-1}=1/4$, 
$p^{(XZ)}_{-1,0}=p^{(XZ)}_{1,0}=1/8$ and
$p^{(XZ)}_{0,0}=0$.
This disarray is nothing to be unexpected: it is just an example of the disorder that is reflected in general terms by the Heisenberg uncertainty principal.

In contrast, let us now consider measurements of the \emph{squares} of the spin components, viz:
\begin{equation}
\hat{S}_x^2=\frac{1}{2}
\begin{bmatrix}
1&0&1\\
0&2&0\\
1&0&1
\end{bmatrix}, 
\hspace{1cm}
\hat{S}_y^2=\frac{1}{2}
\begin{bmatrix}
1&0&-1\\
0&2&0\\
-1&0&1 
\end{bmatrix}, 
\hspace{1cm}
\hat{S}_z^2=
\begin{bmatrix}
1&0&0\\
0&0&0\\
0&0&1
\end{bmatrix}.
\end{equation}
It can be shown by simple matrix multiplication that these three operators all commute with each other, and consequently they have a common set of eigenvectors: 
$\ket{u_1}=(\ket{1}-\ket{-1})/\sqrt{2}$, 
$\ket{u_2}=(\ket{1}+\ket{-1})/\sqrt{2}$ and 
$\ket{u_3}=\ket{0}$,  and common eigenvalues $0$ and $1$, the latter being doubly degenerate (although these eigenvalues do \emph{not} all correspond the same eigenvectors for all three $\hat{S}_i^2$ operators).

Since these three quantities commute, in principle, they can all three be measured simultaneously.  One might idly suppose that their measurement outcomes are independent, and randomly selected to be $0$ or $1$, thus the sum of the three measurements will range from $0$ to $3$.  However, since the system has spin $S=1$, $\hat{S}_x^2+\hat{S}_y^2+\hat{S}_z^2=S(S+1)\hat{I}=2\hat{I}$, and thus 
the sum of the three measurement outcomes must add to 2. To elaborate, since the sum of $\hat{S}_x^2$, $\hat{S}_y^2$, and $\hat{S}_z^2$ is proportional to the identity multiplied by $2$, this implies that a measurement of this sum will always yield $2$, since all vectors, and consequently all quantum states, are eigenvectors of the identity operator. That is why we say that the measurement results of their sums have to equal 2.

Let us consider the following example: suppose our system is once again prepared in the state $\ket{\varphi}=\ket{1}$ and that we measure $\hat{S}^2_x$ and $\hat{S}^2_y$. If they were measured singly, the results, using Born's rule, are the same: $0$ or $1$ with the equal probability of $1/2$. If these were independent random variables, the joint probabilities $p_{ab}=p_ap_b=1/4$ for all outcomes; i.e., for $a,b \in \{ 0, 1 \}$.  However, using eq.(\ref{pab}) we find $p_{01}=p_{10}=1/2$ and $p_{00}=p_{11}=0$.  Even though they commute, the measurement outcomes are not independent, since $p_{ab}\neq p_ap_b$.  Note that which variables are contextual ($\hat{S}^2_x$ and $\hat{S}^2_y$ in this example) depends on our choice of initial state $\ket{\varphi}$.  For this state, the outcome of a measurement of $\hat{S}^2_z$ is always $1$, independent of the outcome of measurements of $\hat{S}^2_x$ and $\hat{S}^2_y$; thus $\hat{S}^2_z$ is not a contextual variable. This notion of state-dependent contextuality is the main topic of this paper.

To assess the role of contextuality in qubit systems, let us construct a calculable measure of contextuality, which we will label by $\textgoth{C} (\hat{\rho})$, where $\hat{\rho}$ is the density matrix of a two-qubit system. The idea is that we use \emph{two} sets of two \emph{commuting} global operators, which are constructed using \emph{non-commuting} single-qubit operators. An example of such a pair of sets is: $\{ \hat{X} \otimes \hat{X}, \hat{Y} \otimes \hat{Y} \}$ and $\{\hat{X} \otimes \hat{Y}, \hat{Y} \otimes \hat{X} \}$, where $\hat{X}$ and $\hat{Y}$ are the $x$ and $y$ Pauli matrices.  
The two sets of observables are measuring the same single-qubit observables $\hat{X}$ and
$\hat{Y}$ on the two individual qubits, albeit in conjunction with different observables on the other qubit. 
If the two global observables are non-contextual, multiplying the averages of the global operators in each set together should give us the same answer, so their difference 
$\langle\hat{X} \otimes \hat{X}\rangle \langle\hat{Y} \otimes \hat{Y}\rangle -\langle\hat{X} \otimes \hat{Y}\rangle \langle\hat{Y} \otimes \hat{X}\rangle $
will be zero; if they are contextual, the two products are not the same and their difference will not equal $0$. It may be that, in some bases, a given state can be contextual and in others it is not. Since what we need to know is if the state is contextual in \emph{any} basis, we need to perform a search by rotating the state until we exhaust all possible bases. That is why $\{ \hat{X} \otimes \hat{X}, \hat{Y} \otimes \hat{Y} \}$ and $\{ \hat{X} \otimes \hat{Y}, \hat{Y} \otimes \hat{X} \}$ need to go through all possible rotations to know with certainty whether we are dealing with a contextual or a non-contextual system.

To generalize this argument, we need to deal with two-qubit commuting operators constructed from arbitrary traceless single-qubit operators, i.e. $\{\hat{C} \otimes \hat{F}, \hat{D} \otimes \hat{G} \}$ and $\{ \hat{C} \otimes \hat{G}, \hat{D} \otimes \hat{F} \}$. We require the global operators in each set to commute, i.e. $[\hat{C} \otimes \hat{F}, \hat{D} \otimes \hat{G}]=0$, but the single-qubit operators do not commute i.e., $[\hat{C}, \hat{D}] \ne 0$ and $[\hat{F}, \hat{G}] \ne 0$. If we write each of the individual single-qubit operators in terms of Pauli matrices such that $\hat{C} = {\bf c}.\hat{\boldsymbol{\sigma}}$, where $|{\bf c}|=1$, $\hat{D} = {\bf d}.\hat{\boldsymbol{\sigma}}$, where $|{\bf d}|=1$, etc., with some algebra, one can show that the commutator relation $[\hat{C} \otimes \hat{F}, \hat{D} \otimes \hat{G}]=0$ implies ${\bf c}. {\bf d} = {\bf f}. {\bf g} =0$; i.e. $\hat{C}$ is orthogonal to $\hat{D}$, and $\hat{F}$ is orthogonal to $\hat{G}$, just like the case with $\hat{X}$ and $\hat{Y}$.  Thus the contextuality will be quantified by the absolute value of the quantity: $\langle \hat{C} \otimes \hat{F} \rangle  \langle \hat{D} \otimes \hat{G} \rangle - \langle \hat{D} \otimes \hat{F} \rangle \langle \hat{C} \otimes \hat{G} \rangle$, where we have to investigate all possibilities for the operators subject to the orthogonality constraints mentioned above. 

To proceed, let us introduce some notation to write this more generally, including single-qubit operators that will be chosen to maximize the expression for contextuality $\textgoth{C} (\hat{\rho})$. First, 
we will denote these averages by $\chi_{ij}$, where
\begin{equation}
\chi_{ij} \equiv Tr\{ \left( \hat{\sigma}_i \otimes \hat{\sigma}_j \right)  \left( \hat{U}_A \otimes \hat{U}_B \right)  \hat{\rho}  \left( \hat{U}_A \otimes \hat{U}_B \right)^\dagger \},
    \label{chiIJ}
\end{equation}
\noindent where $Tr$ stands for \emph{trace}, $\hat{\sigma}_i$ corresponds to the $i$-th Pauli matrix (i.e. $\hat{\sigma}_1=\hat{X}$ and $\hat{\sigma}_2=\hat{Y}$, and $\hat{U}_A$ and $\hat{U}_B$ are single-qubit unitary operators applied on qubits A and B, respectively. In terms of  $\chi_{ij}$ we can then define a measure of contextuality as follows:
\begin{equation}
\textgoth{C} (\hat{\rho}) = \underset{\{ \hat{U}_A \hat{U}_B \}}{\rm Max} \left( \chi_{11}\chi_{22}-\chi_{12}\chi_{21} \right).
    \label{chiCon}
\end{equation}

We can derive an explicit expression for this quantity.  The density matrix may be written in terms of the single-qubit Pauli operators as follows:
\begin{equation}
\hat{\rho} = \frac{1}{4} \sum_{\mu, \nu = 0}^{3} \Gamma_{\mu \nu} \left( \hat{\sigma}_{\mu} \otimes \hat{\sigma}_{\nu} \right),
    \label{rhoFano}
\end{equation}
where $\hat{\sigma}_0$ is the identity matrix and 
$\Gamma_{\mu \nu} = \text{Tr}\{ \hat{\rho} \left( \hat{\sigma}_{\mu} \otimes \hat{\sigma}_{\nu} \right) \}$ is a real matrix, with $\Gamma_{00} = 1$. Using this representation for $\hat{\rho}$, the properties of the trace and the Pauli matrices, as well as the representation for 3 $\times$ 3 orthogonal rotation matrices $\mathcal{R}^{(A)}_{ik} = \frac{1}{2}Tr\{ \hat{\sigma}_i \hat{U}_A \hat{\sigma}_k \hat{U}_A^\dagger \}$ and $\mathcal{R}^{(B)}_{jl} = \frac{1}{2}Tr\{ \hat{\sigma}_j \hat{U}_B \hat{\sigma}_l \hat{U}_B^\dagger \}$, $\chi_{ij}$ can be shown to be:
\begin{equation}
\chi_{ij} = \sum^{3}_{k,l =1} \mathcal{R}^{(A)}_{ik} \Gamma_{kl} \left( \mathcal{R}^{(B)}_{lj} \right)^T.
    \label{chiIJSV}
\end{equation}
\noindent Using the singular value decomposition of the $3 \times 3$ sub-matrix $\Gamma_{kl}$ ($k,l = 1,2,3$), where $s_p$ ($p=1,2,3$) are its singular values, assuming $s_1 > s_2 > s_3$, and using rotations for qubit A and qubit B so that the $x$ and $y$ directions align along the vectors associated with the first and second singular values, respectively, one can show that: $\chi_{11} = s_1$, $\chi_{22} = s_2$, and $\chi_{12} = \chi_{21} = 0$. Consequently, the measure of contextuality for a general $\hat{\rho}$ is given by:
\begin{equation}
\textgoth{C} (\hat{\rho}) = s_1 s_2. 
    \label{chiFinal}
\end{equation}
\noindent This is the main result of this work.

\begin{figure}[h]
\centerline{\includegraphics[width=15cm]{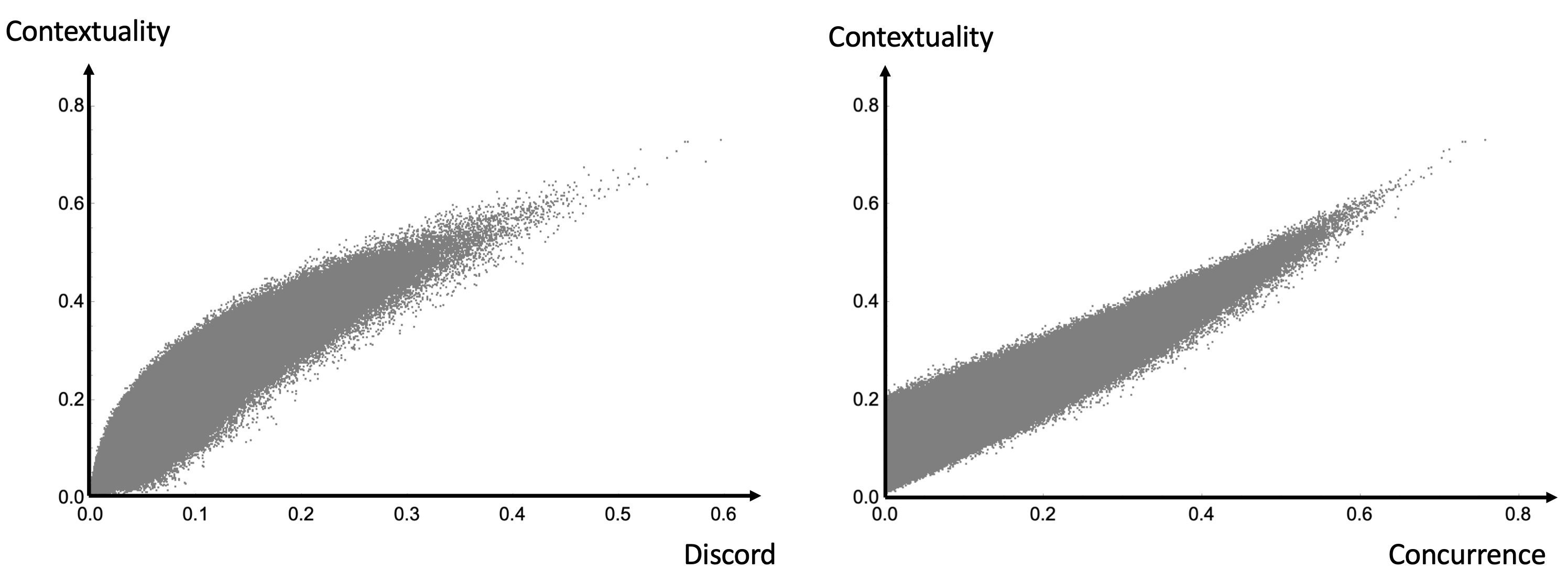}}
\caption{Plots of Discord and Contextuality (left) and Concurrence and Contextuality (right) for $10^6$ random density matrices.}
\label{fig:PlotchiCQ}
\end{figure}

Now we will take this result and start applying it to discover interesting physics. Recall in \cite{Asma2022}, it was shown, for a specific set of measurement operators; i.e., without optimization, that diagonal states; i.e., states without discord, taken to be the set of classical states \cite{Modi}, are non-contextual. What does eq.(\ref{chiFinal}) tell us? For diagonal states, $\Gamma_{kl} =0$ if $k$ or $l$ is equal to $1$ or $2$. A consequence of that is that $s_1= \Gamma_{33}$ and $s_2 = s_3 =0$. Therefore, for classical states, \emph{the contextuality, like the discord, is equal to zero}:
\begin{equation}
\textgoth{C}_{classical} (\hat{\rho}) = 0. 
    \label{chiFinalCl}
\end{equation}
In \cite{Asma2022}, examples of states with non-zero discord were shown to be non-contextual for a specific set of commuting operators. What happens if we invoke the optimization introduced here? We evaluated both \emph{optimized} contextuality and discord for $10^6$ randomly generated density matrices, and found that the only states that had zero discord also had zero contextuality, and vice versa. This is because by searching in various bases, the optimized measure eq.(\ref{chiFinal}) was able to identify the set of rotated operators that made the system contextual. Therefore, we can conclude: \emph{A two-qubit system is contextual if and only if it is non-classical}. This is, of course, by taking non-classicality of the state to mean that its discord is greater than 0. However, we also found that, for the case of discordant states in general, discord and contextuality do not coincide, but have a broad relationship. Moreover, we also found that by looking at the relationship between contextuality and entanglement of these density matrices, there were points on the contextuality axis, meaning that, for generally mixed states, you can have states that are separable, but at the same time contextual. The opposite was not true though; none of the non-contextual states were entangled. This is consistent with similar observations made with regards to the relationship between discord and entanglement \cite{AsmaDiscord}. See Figure \ref{fig:PlotchiCQ}.

What about contextuality and entanglement for pure states? How are they related? Let us first look at the most general two-qubit case:
\begin{equation}
\ket{\psi} = a \ket{00}+b \ket{01}+c \ket{10}+d \ket{11}.
\label{psiPure}
\end{equation}
The study of the state in (\ref{psiPure}) can be simplified without loss of generality using the Schmidt Decomposition Theorem, which states that any such pure state can be written as:
\begin{equation}
\ket{\psi} =\hat{U}_A \otimes \hat{U}_B (\lambda_0 \ket{00}+\lambda_1 \ket{11}),
\label{psiSchmidt}
\end{equation}
\noindent where $\hat{U}_A$ and $\hat{U}_B$ are single-qubit unitary operators acting on qubits A and B, respectively, and $\lambda_0$ and $\lambda_1$ are the square roots of the eigenvalues of the reduced density matrices representing the two qubits (they are identical for the individual two qubits of the pure state) \cite{Eberly}.

The entanglement, as characterized by the Concurrence, is a global measure which is invariant under single-qubit unitary operators.  Hence the state, without losing any information about global correlations, can be written using the Schmidt decomposition as:
\begin{equation}
\ket{\psi} =\lambda_0 \ket{00}+\lambda_1 \ket{11},
\label{simpPsiSchmidt}
\end{equation}
where $\lambda_0$ and $\lambda_1$ are real, non-negative numbers with $\lambda_0^2+\lambda_1^2=1$.
The Concurrence \cite{Wootters,AsmaDaniel} for the state in (\ref{simpPsiSchmidt}) is $C=2\lambda_0\lambda_1$. To find contextuality, we apply eq.(\ref{chiFinal}) to this state (\ref{simpPsiSchmidt}), and we find that the necessary singular values are: $\lambda_0^2+\lambda_1^2=1$ and $2\lambda_0\lambda_1$ (doubly degenerate). Since $2\lambda_0\lambda_1\le 1$, multiplying the largest two give us the contextuality for the general pure state:
\begin{equation}
\textgoth{C}_{pure} (\hat{\rho})=2\lambda_0\lambda_1.
\label{chiPsi}
\end{equation}
\noindent \emph{Thus entanglement and contextuality are identical for two-qubit pure states}.  This means that when the system is entangled, it is also contextual, and when it is separable, it is non-contextual. It is not the first time that measures of quantum correlations have been shown to coincide when the state is pure, such as with discord and entanglement \cite{AsmaDiscord}. A consequence of the latter is that, in the case of pure states, discord is also the same as contextuality.

In conclusion, we have introduced a simple measure for two-qubit contextuality based on applying optimization techniques to the fundamental ideas that defines it: it is the product of the two larger singular values of the $3\times3$ real matrix $\Gamma_{i j} = \text{Tr}\{ \hat{\rho} \left( \hat{\sigma}_{i} \otimes \hat{\sigma}_{j} \right)\}$. We then used this result to explore the relationship that contextuality has with other quantum measures. We conclude that for pure states, contextuality is the same as entanglement and discord. For mixed states, we found that non-discordant states are also non-contextual, and vice versa, even though when the quantities are non-zero their relationship is broad. With regards to mixed-state contextuality, there are states that are contextual and have zero entanglement, but not the other way round; i.e., if a state is non-contextual, it cannot be entangled.

We would like to thank Joseph H. Eberly for valuable discussions.


\begin{thebibliography}{}
\bibitem{Peres1990} A. Peres, ``Incompatible results of quantum measurements,'' \emph{Phys. Lett. A} {\bf 151} (3,4), 107 (1990).
\bibitem{Born}  M. Born, ``Zur Quantenmechanik der Sto{\ss}vorg\"ange.'' \emph{Zeitschrift für Physik.} {\bf 37} (12): 863–867 (1926).
\bibitem{Bell} J. S. Bell, ``On the Problem of Hidden Variables in Quantum Mechanics," 
\emph{Rev. Mod. Phys.} {\bf 38} (3): 447–452 (1966).
\bibitem{KS} S. Kochen and E. P. Specker, ``The problem of hidden variables in quantum mechanics," 
\emph{J. Math. and Mech.} {\bf 17} (1), 59-87 (1967).
\bibitem{mermin} N. D. Mermin, ``Hidden variables and the two theorems of John Bell,'' \emph{Rev. Mod. Phys.} {\bf 65}: 803-815 (1993).
\bibitem{laloe} F. Lal{\"o}e, \emph{Do we really understand quantum mechanics?} (Cambridge University Press, Cambridge, 2019).
\bibitem{ADBook} A. Al-Qasimi and D. F. V. James, \emph{Quantum Information: A First Course} (Cambridge University Press, Cambridge, 2025).
\bibitem{Schrodinger1935} E. Schr{\"o}dinger, ``Discussion of Probability Relations between Separated Systems,'' \emph{Math. Proc. Camb. Phil. Soc.} {\bf 31}(4), 555–563 (1935).
\bibitem{JL03}R. Jozsa and N. Linden, ``On the role of entanglement in quantum-computational speed-up,''
\emph{Proc. Roy. Soc. (London)} {\bf A 459}, 2011-2032 (2003).
\bibitem{OllivierZurek} H. Ollivier and W. H. Zurek, ``Quantum Discord: A Measure of the Quantumness of Correlations,'' \emph{Phys. Rev. Lett.} {\bf 88} (1),  017901 (2002).
\bibitem{DSC08} A. Datta, A. Shaji and C. M. Caves, ``Quantum discord and the power of one qubit,''
\emph{Phys. Rev. Lett.} {\bf 100}, 050502 (2008).
\bibitem{Raussendorf13} R. Raussendorf, ``Contextuality in measurement-based quantum computation,'' \emph{Phys. Rev. A} {\bf 88}, 022322 (2013).
\bibitem{HWVE} M. Howard, J. Wallman, V. Veitch and J. Emerson, ``Contextuality supplies the `magic' for quantum computation,'' \emph{Nature} {\bf 510}, 351-355 (2014).
\bibitem{FShahandeh21} F. Shahandeh, ``Quantum computational advantage implies contextuality,'' http://arxiv.org/abs/2112.00024v1 (2021).
\bibitem{ABM17} S. Abramsky, R. S. Barbosa, and S. Mansfield, ``The Contextual Fraction as a Measure of Contextuality,'' \emph{Phys. Rev. Lett.} {\bf 119}, 050504 (2017).
\bibitem{BCGKL22} C. Budroni, A. Cabello, O. G\"uhne, M. Kleinmann, and Jan-\AA ke Larsson, ``Kochen-Specker contextuality,'' \emph {Rev. Mod. Phys.} {\bf 94}, 045007 (2022).
\bibitem{Wootters} W. K. Wootters, ``Entanglement of Formation of an Arbitrary State of Two Qubits,'' \emph{Phys. Rev. Lett.} \textbf{80}, 2245 (1998).
\bibitem{Asma2022} A. Al-Qasimi, ``Contextuality and Quantum Discord,'' \emph{Phys. Lett. A} {\bf 449}, 128347 (2022).
\bibitem{Modi} K. Modi, T. Paterek, W. Son, V. Vedral, and M. Williamson,``Unified View of Quantum and Classical Correlations,'' {\em Phys. Rev. Lett.} {\bf 104}, 080501 (2010).
\bibitem{AsmaDiscord} A. Al-Qasimi and D. F. V. James, ``Comparison of the attempts of quantum discord and quantum entanglement to capture quantum correlations,'' \emph{Phys. Rev. A} {\bf 83},  032101 (2011).
\bibitem{Eberly} J. H. Eberly, ``Schmidt analysis of pure-state entanglement,'' \emph{Laser Physics} {\bf 16}, 921 (2006).
\bibitem{AsmaDaniel} A. Al-Qasimi and D. F. V. James, ``Sudden death of entanglement at finite temperature,'' \emph{Phys. Rev. A} {\bf 77},  012117 (2008).
\end{thebibliography}
\end{document}